\documentclass[a4paper,11pt,reqno,superscriptaddress,nofootinbib]{revtex4}
\usepackage{amsmath,amsfonts,amssymb,bm,graphicx}
\usepackage{float}
\usepackage{booktabs}
\usepackage{xcolor}
\usepackage{tikz}
\usetikzlibrary{decorations.pathmorphing,arrows.meta,shapes.geometric,patterns}
\usepackage{hyperref}
\hypersetup{colorlinks=true,linkcolor=blue!50!black,citecolor=blue!50!black,urlcolor=blue!50!black}

\newcommand{\Pc}{\mathcal P}
\newcommand{\Teff}{T_{\text{eff}}}
\newcommand{\beff}{\beta_{\text{eff}}}

\newif\ifmarkup
\markuptrue
\definecolor{newcol}{HTML}{0B4FBF}
\definecolor{delcol}{HTML}{C0392B}
\definecolor{notecol}{HTML}{1E7B4F}
\newcommand{\new}[1]{\ifmarkup{\color{newcol}#1}\else#1\fi}
\newcommand{\del}[1]{\ifmarkup{\color{delcol}\footnotesize[$-$\,#1\,$-$]}\fi}
\newcommand{\note}[1]{\ifmarkup{\color{notecol}\sffamily\small[Note: #1]}\fi}
\markupfalse
\begin{document}

\title{The mitochondria paradox:\\ where Boltzmann and Clausius temperatures separate}

\author{Faezeh Khodabandehlou and Christian Maes\\{\it Department of Physics and Astronomy, KU Leuven, Belgium}}

\begin{abstract}
Molecular thermometers report mitochondria up to 10\,K hotter than their surroundings, while heat conduction \new{with the available metabolic power} allows at most microkelvins. The paradox rests on reading the thermometer as the temperature of the water around it. \del{But ratiometric}\new{Ratiometric} thermometers \new{instead} read \new{the} population statistics \new{of the probe molecule}, and quenching or lifetime methods, such as the dye reporting mitochondria near 50\,$^\circ$C, measure \new{its} escape rates, i.e., dynamical activity. In an agitated system\new{, driven by non-thermal kicks from the respiratory machinery,} both can read `hot' while the heat \new{that the agitation} deliver\del{ed}\new{s} to the \del{environment}\new{surrounding water} stays tiny: it saturates for strong agitation and is suppressed at the mechanical contact for slow, persistent driving. \new{In a three-state probe, a reading 8\,K above the bath goes with $3\times10^{-8}$\,pW of heat per probe molecule.} Mitochondria may \new{read} hot, but \new{in the sense of their thermometers' populations and activity,} not in the sense of heat\new{: the matrix water stays at the temperature of the cell}.
\end{abstract}

\maketitle

\ifmarkup
\note{Reading guide. Blue: new or rewritten text. Red, small, in [$-$\,\dots\,$-$]: proposed deletions. Green: comments to the authors. Set \texttt{$\backslash$markupfalse} in the preamble for the clean version.}
\fi

\section{The paradox}\label{sec:paradox}

Away from equilibrium, a thermometer may tell us little about how much heat flows, and living cells are a good place to see that. Mitochondria \del{serve as the primary sites of aerobic ATP production and metabolic heat generation in most eukaryotic cells}\new{are the main sites of aerobic ATP production in most eukaryotic cells, and much of the free energy released by respiration is dissipated there as metabolic heat}. With the mitochondria-targeted dye MitoThermo Yellow (MTY), Chr\'etien \emph{et al.}\ found that mitochondria in human cells kept at 38\,$^\circ$C run some 10\,K hotter when the respiratory chain is fully active~\cite{chretien}. Other fluorescent, diamond-based and polymer thermometers also report elevated intracellular temperatures~\cite{okabe,kucsko}. \note{Check that \cite{kucsko} supports this: as far as we know, Kucsko \emph{et al.}\ demonstrate nanodiamond thermometry with externally induced (laser) heating, not an endogenous temperature excess. Cite \cite{homma} here instead or in addition.} \del{Such an excess may seem catastrophic, and Fourier heat conduction forbids it.}\new{Such an excess is hard to reconcile with heat conduction.} Keeping a region of radius $R\simeq0.5\,\mu$m at $\Delta T=10$\,K above water (thermal conductivity $\kappa\simeq0.6$\,W\,m$^{-1}$K$^{-1}$) takes $4\pi\kappa R\,\Delta T\simeq4\times10^{7}$\,pW, while a whole cell runs on about $10^{2}$\,pW and a mitochondrion on about $10^{-1}$\,pW~\cite{baffou,suzuki2015,bionumbers,macherel}. That \new{mismatch, known as the} ``$10^5$ gap'' \new{from the comparison for a whole cell~\cite{baffou,suzuki2015} and about $10^8$ for a single mitochondrion,} has been blamed on calibration in the crowded matrix, or on transient spikes that would still heat the solvent~\cite{lane,macherel,fahimi}.

\new{The argument behind the gap takes the reading of a molecular thermometer to be the temperature of the water around it. Only the latter is tied to heat: keeping water 10\,K above its surroundings requires the heat flux computed above. The reading itself is a statement about the thermometer molecule, which we call the \emph{probe}: how its internal states are populated, or how fast it leaves one of them. Our resolution is that respiration agitates the probe, through non-thermal kicks, fields and stresses from the respiratory machinery. This agitation changes populations and escape rates, so that the calibrated reading is hot, while the energy it puts through the probe into the water is minute and bounded. The matrix water then stays at the temperature of the cell, and the thermometer reads hot anyway: no heat flux of $10^{7}$\,pW is needed, and there is no conflict with heat conduction.}

\new{Two words carry the argument, and we fix their meaning here.}
\new{\begin{itemize}
\item \emph{Probe}: the thermometer molecule, i.e., the degrees of freedom whose statistics are read out and converted into a temperature through an equilibrium calibration curve. We use three probes: the MTY dye (Section~\ref{sec:mty}); the three-state probe of Fig.~\ref{fig:model}, a generic slow molecular switch that can be read through its populations or its dwell times (Sections~\ref{sec:drive}--\ref{sec:classB} and \ref{sec:saturating}); and a probe that senses a local deformation of the membrane (Section~\ref{decoupling}).
\item \emph{Heat}: energy delivered to, or taken from, the surrounding water. Four kinds appear, and only the second decides the paradox. (a) \emph{Metabolic heat}, released by the chemistry of respiration, about $0.1$\,pW per mitochondrion; it is the budget in the $10^5$ gap and it is not changed by our argument. (b) \emph{Agitation heat} $\bar\Pc$, the steady power that the agitation puts through a probe, or through the membrane coordinate it senses, and that leaves into the water; it is what a hot reading actually costs (Section~\ref{clas}). (c) \emph{Optical heat}, the excitation light absorbed by a dye and released by quenching (Section~\ref{sec:mty}); it is present during calibration as well. (d) \emph{Excess heat}, the transient heat exchanged, on top of the steady flux, when the bath temperature is changed (Section~\ref{sec:warming}).
\end{itemize}}

We argue that the paradox dissolves through a distinction that is sharp in nonequilibrium statistical mechanics and blurred only by equilibrium habits. Temperature $T$ is tied to three aspects of a system: how often each state is visited (Boltzmann), how frenetic the system is in jumping between states \new{(kinetic)}, and how much heat is exchanged with the surroundings (Clausius). \del{That also relates to whether Boltzmann or Clausius entropy $S(E)$ as function of energy $E$ is used in the definition $1/T = (\partial S/\partial E)_{V,N}$.}\new{The first and the last correspond to using, in $1/T=(\partial S/\partial E)_{V,N}$, a Boltzmann entropy built on occupation statistics or a Clausius entropy built on exchanged heat~\cite{negative}.} In equilibrium, they all coincide. In steady nonequilibria, where systems are kept away from equilibrium by a continuous supply of energy, the three definitions separate~\cite{casasjou,puglisi,negative}. That can be made precise (but rarely very explicit), e.g. via the notion of \emph{quasipotential} $\Phi(x)=-\log\rho(x)$ giving the landscape of occupation statistics: its minima are the most visited states, and in equilibrium it is the energy divided by $k_BT$\new{, up to a constant}. The time-symmetric reactivities, giving the traffic of transitions irrespective of their direction, do not enter the occupation statistics in equilibrium. Out of equilibrium $\Phi$ is no longer fixed by energies only, and changes in time-symmetric activity may change the occupations. \del{Importantly, comparing with the Clausius side of things, absorbing heat does not necessarily lead to a more uniform occupation of energy levels.}\new{As a consequence, the occupations need not follow the bath: in Section~\ref{sec:warming}, warming the bath makes the occupations of an agitated probe less uniform, and the probe gives heat back to the water.} \note{The deleted sentence did not match the example of Section~\ref{sec:warming}: there the probe \emph{releases} heat and becomes less uniform, which is the equilibrium-like pairing; the anomaly is with respect to the bath temperature.}

Hot spots of activated degrees of freedom were introduced in~\cite{sun}; a linear probe in slow active noise, reading a frequency-weighted effective temperature~\cite{ckp}, is treated in~\cite{LeightonMachta2026}. \new{There the probe is a linear degree of freedom, and the active noise must be slow for the hot reading to be cheap in heat. Here the probe has discrete states and is read out through populations or escape rates, as real molecular thermometers are; the agitation is memoryless; and we add two mechanisms that limit the heat (saturation and the mechanical contact) and a test that separates a hot probe from a hot matrix.} \note{Check that this characterization of \cite{LeightonMachta2026} is fair.}

The paper is organized as follows. Section~\ref{sec:drive} asks where agitation can come from in a mitochondrion and how large it must be. Sections~\ref{sec:classA} and~\ref{sec:classB} work out what population and escape-rate thermometers read in an agitated probe, with the MTY dye as the main example. Section~\ref{clas} turns to the Clausius side: the heat that the agitated degrees of freedom deliver to the water\new{ (the agitation heat (b))}, its saturation and \new{its} decoupling \new{from the water at the mechanical contact}. A warming test is \del{included in}\new{proposed in} Section~\ref{sec:warming}. Section~\ref{sec:concl} concludes.

\section{The agitation}\label{sec:drive}

Thermal motion is not the only source of molecular kicks in a living cell. Violations of the fluctuation--dissipation relation and of detailed balance at mesoscopic scales are well documented in the cytoskeleton, the cytoplasm and in membranes~\cite{mizuno,guo,turlier,battle}. The inner mitochondrial membrane is a particularly active place, densely packed with molecular machines. Respiratory complexes pump protons with turnover rates of $10^1$--$10^3$\,s$^{-1}$, and ATP synthase rotates at up to $\sim10^2$ revolutions per second~\cite{yasuda}. Each turnover event releases free energy in a region of nanometre size and produces a conformational kick, a change of the local electric field (from proton translocation), and viscoelastic stresses in the membrane and the crowded matrix. None of this is thermal. It supplies energy and changes the \emph{activity}, the rate of transitions, of whatever sits nearby. That is what we call agitation and quantify by a rate $\varepsilon$ in the model below. \del{Thinking of one turnover in a hundred switches,}\new{If about one turnover in a hundred of a neighbouring machine switches the probe,} we estimate $\varepsilon\sim0.1$--$10$\,s$^{-1}$ \new{per probe}, so that $\varepsilon\sim2$\,s$^{-1}$ (the value used below) is reasonable, while a larger $\varepsilon$ is not excluded.

\new{Whether the hot readings in respiring mitochondria come from such agitation can be tested by switching respiration on and off while reading the same mitochondria with thermometers of different class or activation energy: agitation makes them disagree, as in Eqs.~\eqref{exact}, \eqref{arrh} and \eqref{lifetime} below, while genuine heating shifts them alike. Changing the bath temperature gives a second test (Section~\ref{sec:warming}).}
\note{This test was commented out in the original, but Section~\ref{sec:mty} refers to it; it is restored here.}

\begin{figure}[H]
\centering
\begin{tikzpicture}[scale=0.85]
\draw[very thick] plot[smooth,tension=0.7] coordinates
  {(-0.7,3.7) (0,0) (1.1,3.0) (2.2,1.0) (3.3,3.0) (4.4,2.0) (5.1,3.7)};
\draw[gray,dashed] (-0.9,3.0)--(5.3,3.0);
\node[gray,left] at (-0.9,3.0) {$B$};
\node[left] at (-0.35,0.15) {$x=0,\ E=0$};
\node[below] at (2.2,0.95) {$x=1,\ E_1$};
\node[below] at (4.4,1.95) {$x=2,\ E_2$};
\draw[{Stealth}-{Stealth},gray,thick] (0.3,1.0) .. controls (0.8,3.6) and (1.5,3.6) .. (1.95,1.6);
\draw[{Stealth}-{Stealth},gray,thick] (2.45,1.6) .. controls (3.0,3.6) and (3.7,3.6) .. (4.15,2.55);
\node[gray] at (2.2,3.85) {thermal, $T$};
\draw[{Stealth}-{Stealth},red!70!black,very thick,decorate,decoration={snake,amplitude=1.3pt,segment length=7pt,pre length=4pt,post length=4pt}] (0.1,-0.2) .. controls (1.5,-1.5) and (4.0,-1.2) .. (4.75,1.4);
\node[red!70!black] at (2.4,-1.35) {agitation $\varepsilon$};
\end{tikzpicture}
\caption{\small{Three-state probe as an energy landscape\new{, standing for a generic slow molecular thermometer}. Thermal jumps between any two states cross barriers of the same height $B$ and satisfy local detailed balance at the temperature $T$ of the heat bath; the agitation (red) kicks the probe between $0$ and $2$ symmetrically at rate $\varepsilon$ and is work, not heat.}}
\label{fig:model}
\end{figure}
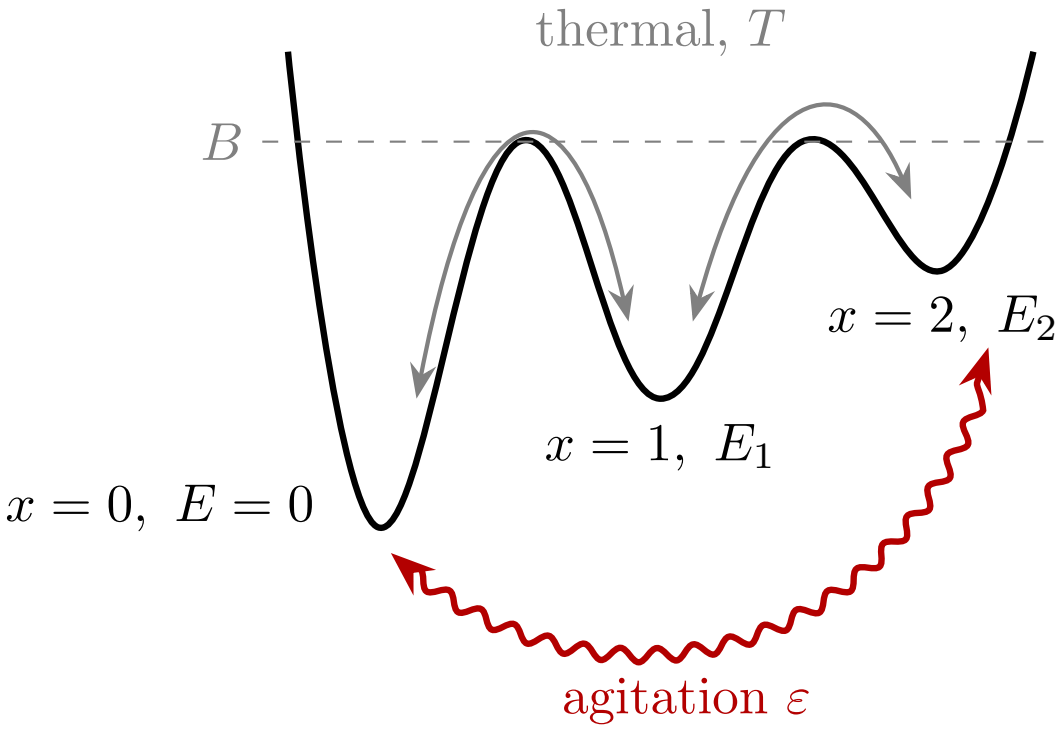

As a minimal toy model of an agitated probe, take three states with energies $0<E_1<E_2$; see Fig.~\ref{fig:model}. Thermal transitions cross a common barrier $B$ with rates $k(x,y)=\nu\, e^{-\beta (B-E_x)}$, $x\neq y$, satisfying local detailed balance~\cite{seifert,peliti}: each thermal jump $x\to y$ releases $E_x-E_y$ as heat into the bath. In addition, transitions $0\leftrightarrow2$ occur at rate $\varepsilon$ in both directions, driven by non-thermal sources in the matrix, so that the pair $(0,2)$ is connected both thermally and by the agitation. \new{The energy these agitated jumps supply is work done on the probe, not heat; it leaves the probe as heat only through the thermal jumps.} That is the agitated switch of~\cite{sun,negative}, memoryless and symmetric. Everything depends on
\begin{equation}
\lambda=\varepsilon\,\tau_p,\qquad \tau_p=\nu^{-1}e^{\beta B},
\end{equation}
comparing the agitation with the thermal activity of the probe: $\tau_p^{-1}$ is the rate of each thermal jump out of state $0$, \del{estimated at $\tau_p = 75 \text{ms}$ (with $B = 0.3\text{ eV}$, $\nu = 10^6\text{ s}^{-1}$ at T=310 K)}\new{and $\tau_p\simeq75$\,ms for $B=0.3$\,eV, $\nu=10^6$\,s$^{-1}$ and $T=310$\,K}. \new{This probe is not a model of the photophysics of MTY, whose excited state lives nanoseconds (Section~\ref{sec:mty}). It stands for a generic slow molecular thermometer, such as a conformational switch, which can be read either through its populations (class A below) or through its dwell times (class B).}

\del{One can associate a temperature to that agitation, but not uniquely.}\new{One can associate a temperature with the agitated probe, but not a unique one.} A calibrated thermometer measures an observable $O$ \new{of its probe} and inverts an equilibrium calibration curve: its reading $T^*$ solves $O_{\rm ss}=O_{\rm eq}(T^*)$, an operational effective temperature~\cite{cugliandolo2011,puglisi}. What $T^*$ means depends on what $O$ is. Two basic mechanisms underlie most molecular thermometers, discussed as class A and class B in Sections~\ref{sec:classA} and~\ref{sec:classB}:
\begin{enumerate}
\item[(A)] \emph{population thermometers} (ratiometric\new{~\cite{homma}}, intensity-ratio, conformational switches) read stationary occupations, i.e., related to the quasipotential;
\item[(B)] \emph{escape-rate thermometers} (intensity quenching, fluorescence lifetime) read how fast an excited (or reference) state is left, i.e., dynamical activity or frenesy~\cite{frenesy}.
\end{enumerate}
Neither \new{reading} is tied to the heat that reaches the \del{solvent}\new{water}, \del{as}\new{which is} taken up in Section~\ref{clas}. Thermometers read populations or escape rates; conduction is about heat. That is the important point: in an agitated system, both thermometric procedures read hot, while the heat \del{the agitated system delivers}\new{that the agitation delivers through the probe} to the surrounding \del{fluid}\new{water} is determined neither by the population nor \new{by} the escape\new{-}rate statistics, but by \del{a Clausius temperature (also limited by kinetics)}\new{the rates at which the agitated degrees of freedom exchange energy with the water}. After all, tracers in active systems are well known to \del{maintain}\new{show} a different effective temperature from that of the solvent~\cite{wulibchaber,maggi,fodor} \del{and it does not imply important heat currents}\new{without a correspondingly large heat current into the solvent}. \del{At any rate, as discussed in Section~\ref{clas}, that current saturates under agitation as it is choked off at the mechanical contact for slow, persistent forcing.}\new{As shown in Section~\ref{clas}, that heat current saturates under strong agitation, and it is choked off at the mechanical contact for slow, persistent forcing.} The water is not the bottleneck: whatever heat arrives \del{is conducted away within a few mitochondrial radii, and simply}\new{spreads over the cell (Section~\ref{decoupling}) and} joins the cell's metabolic heat flux. \del{It contributes to the body's overall heat balance.}\new{Like all metabolic heat, it contributes to the body's heat balance, not to a local hot spot.}

\section{Class A: populations and quasipotential}\label{sec:classA}

Write the stationary occupations of the internal states of the \del{system}\new{probe} as $\rho(x)\propto e^{-\Phi(x)}$. In equilibrium, $\Phi(x)=\beta E(x)$ \new{(up to a constant)} with $\beta=1/k_BT$, and that is what calibration assumes. A ratiometric reading of states $x$ with respect to a reference state $x^*$ therefore reports
\begin{equation}\label{beff}
\beff(x)=\frac{\Phi(x)-\Phi(x^*)}{E(x)-E(x^*)}=\frac{1}{E(x)-E(x^*)}\,\log\frac{\rho(x^*)}{\rho(x)},
\end{equation}
as state-dependent effective inverse temperatures of~\cite{negative}. Out of equilibrium, $\Phi$ and the $\beff(x)$ depend on time-symmetric kinetic parameters such as barriers and reactivities that play no role in static equilibrium statistics~\cite{frenesy}.

\begin{figure}[H]
\centering
\includegraphics[width=\linewidth]{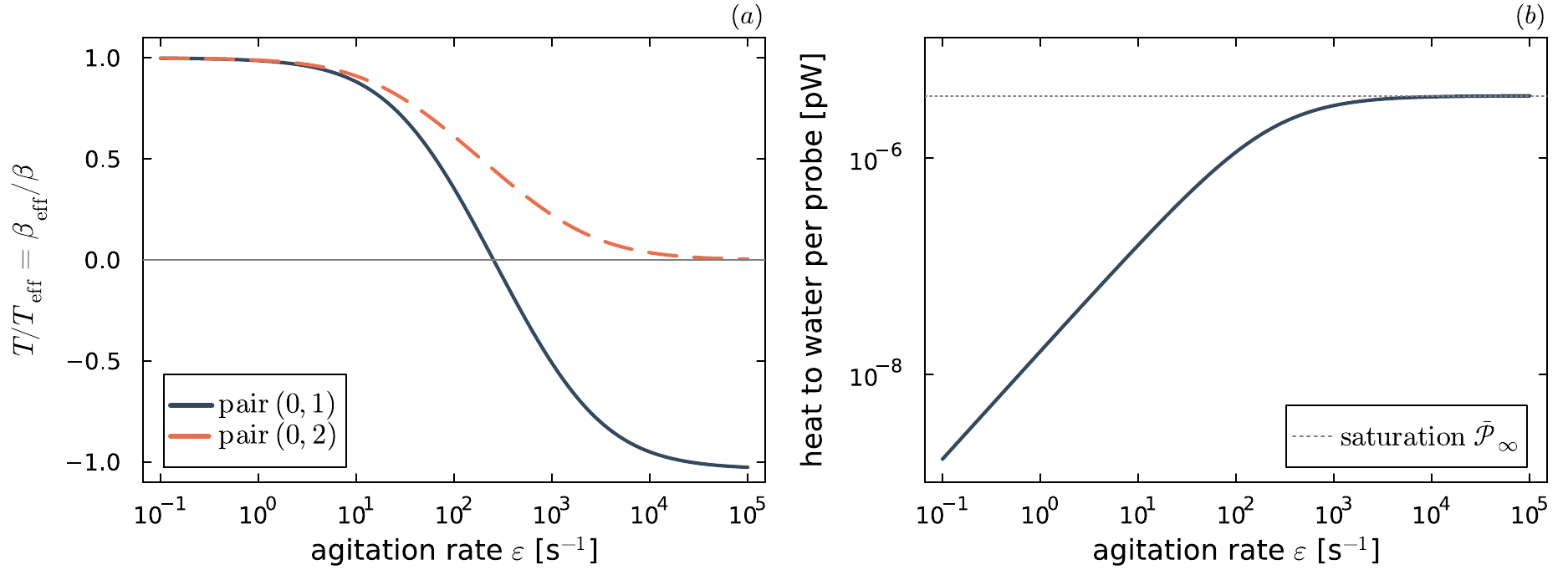}
\caption{\del{Decoupling}\new{Readings and agitation heat of the agitated three-state probe} at $T=310$\,K\del{ for the agitated three-state probe}. (a) Effective temperatures with $x^*=0$ in \eqref{exact}, {\it versus} the agitation rate. The pair $(0,2)$ heads to infinite temperature; the pair $(0,1)$ inverts at $\varepsilon\simeq250$\,s$^{-1}$. (b) Heat delivered to the \del{bath}\new{water} per probe molecule, Eq.~\eqref{power}, saturating at $\bar\Pc_\infty$ of Eq.~\eqref{pinf}. Parameters: $E_1=0.05$\,eV, $E_2=0.12$\,eV, $B=0.3$\,eV, $\nu=10^{6}$\,s$^{-1}$, so that $\tau_p\simeq75$\,ms.}
\label{fig:decoupling}
\end{figure}

Coming to the \del{toy-model}\new{three-state probe} of Fig.~\ref{fig:model}, with $x_1=e^{\beta E_1}$ and $y=e^{\beta E_2}$, the stationary populations are, exactly,
\begin{equation}\label{rho}
\frac{\rho(1)}{\rho(0)}=\frac{3y+\lambda\,(1+y)}{x_1\,(3y+2\lambda)},\qquad
\frac{\rho(2)}{\rho(0)}=\frac{3+2\lambda}{3y+2\lambda},
\qquad x_1=e^{\beta E_1},\;\; y=e^{\beta E_2},
\end{equation}
which reduce to the Boltzmann ratios $1/x_1$ and $1/y$ at $\lambda=0$. With $u=\lambda\,(y-1)/(3y+2\lambda)$, the readings~\eqref{beff} with respect to $x^*=0$ are then exactly
\begin{equation}\label{exact}
\beff(1)=\beta-\frac{\log(1+u)}{E_1},\qquad \beff(2)=\beta-\frac{\log(1+2u)}{E_2}.
\end{equation}
Both are hot, and they differ. \new{Writing $\Teff(x)=1/k_B\beff(x)$ and $\Delta T_x=\Teff(x)-T$ for the excess readings,} \del{For}\new{for} weak agitation\new{,} $\Delta T_1\simeq k_BT^2u/E_1$ and $\Delta T_2\simeq 2k_BT^2u/E_2$ with $u\simeq\lambda(1-e^{-\beta E_2})/3$; their ratio $E_2/2E_1$ is free of kinetic parameters. Yet, for strong agitation, $\Teff(2)\to\infty$ and the pair $(0,1)$ inverts once $\log(1+u)>\beta E_1$; see Fig.~\ref{fig:decoupling}(a). Note that the readings depend on the barrier $B$ through $\tau_p$. Irrelevant for populations in equilibrium, the barrier here decides what the thermometer shows.

\note{The caption title ``Decoupling'' clashed with Section~\ref{decoupling}, which is about a different mechanism.}

\section{Class B: escape rates and frenesy}\label{sec:classB}

\subsection{Escape-rate thermometer}

A lifetime or quenching thermometer reads the total rate $k$ at which a state \new{of its probe} is left; its inverse is the mean dwell time in that state. Its calibration curve is the equilibrium rate, typically of Arrhenius form $k_{\rm eq}(T)=a\,e^{-E_a/k_BT}$ with activity $a$ and activation energy $E_a$. The reading $T^*$ is defined by $k_{\rm eq}(T^*)=k_{\rm ss}$, where $k_{\rm ss}$ is the rate measured in the agitated steady state. Suppose the agitation raises the activity of the channel by a factor $1+\eta$, at the same barrier and the same thermodynamic force. That is a purely frenetic modification: $k_{\rm ss}=(1+\eta)\,k_{\rm eq}(T)$. Then $a\,e^{-\beta^*E_a}=(1+\eta)\,a\,e^{-\beta E_a}$, i.e.,
\begin{equation}\label{arrh}
\beta^*=\beta-\frac{\log(1+\eta)}{E_a},\qquad
\Delta T=T^*-T=T\,\frac{s}{1-s}\simeq\frac{k_BT^2}{E_a}\,\eta,\qquad s=\frac{k_BT\log(1+\eta)}{E_a}.
\end{equation}
Only the activity $\eta$ enters, not the energy supplied by the agitation, and the reading is hotter the smaller the activation energy. Compared with class A, the barrier now plays the role that the level spacing played there.

\subsection{MTY thermometer}\label{sec:mty}

The measurement of~\cite{chretien} belongs to class B. MTY is a rosamine dye with a single emission channel, whose intensity decreases by about 2.7\% per degree in aqueous solution~\cite{arai,chretien,lane}; it is not ratiometric. Its excited state is left either by emitting a photon (rate $k_r$) or by a non-radiative \emph{quenching event} (rate $k_{nr}=a\,e^{-\beta E_a}$), in which the excitation energy of about 2\,eV turns into heat; see Fig.~\ref{fig:mty}. \new{That heat is optical heat, type (c) of Section~\ref{sec:paradox}: it comes from the excitation light, not from metabolism. A faster quenching channel shifts part of the absorbed light energy from fluorescence into heat, so the extra heat is bounded by the optical power the dye absorbs; the same light-induced heating is present during calibration~\cite{baffou}. It plays no role in the paradox.} Under steady illumination the intensity is
\begin{equation}\label{mty}
I\propto\frac{k_r}{k_r+k_{nr}},
\end{equation}
so it is set by the total escape rate from the excited state, not by a Boltzmann ratio. A reading of $T+10$\,K means an intensity $0.973^{10}\simeq0.76$ of that at $T$, i.e., a total decay rate about 30\% larger. If the matrix raises the activity of the quenching channel, $a\to a(1+\eta)$, at fixed barrier and force, this requires $\eta\simeq0.3$ for a weakly emissive dye (in general $\eta=0.3/(1-\phi)$ with $\phi$ the fluorescence quantum yield), as sketched in the right panel of Fig.~\ref{fig:mty}. The measured slope fixes $E_a\simeq0.22$\,eV (for $\phi\ll 1$), about $8k_BT$, and Eq.~\eqref{arrh} then returns $\Delta T\simeq10$\,K, as it should (within the $\sim10\%$ accuracy of a constant calibration slope).

\definecolor{figNavy}{HTML}{34495E}
\definecolor{figCoral}{HTML}{E8704F}
\definecolor{figTeal}{HTML}{2A9D8F}
\definecolor{figGold}{HTML}{E9B824}
\begin{figure}[t]
\centering
\begin{tikzpicture}[font=\small,
  lvl/.style={figNavy,line width=1.2pt},
  lbl/.style={font=\footnotesize,inner sep=1.5pt},
  absorb/.style={figTeal,line width=1.3pt,-{Stealth[length=5pt]}},
  photon/.style={figGold!85!black,-{Stealth[length=5pt]},decorate,decoration={snake,amplitude=1.6pt,segment length=6pt,post length=5pt}},
  quench/.style={figCoral,-{Stealth[length=5pt]}},
  kick/.style={figCoral!80!black,line width=0.7pt,-{Stealth[length=3pt]},decorate,decoration={snake,amplitude=0.9pt,segment length=3.5pt,post length=3pt}},
  heat/.style={figCoral!70,line width=0.6pt,decorate,decoration={snake,amplitude=1.2pt,segment length=4pt}}]

% \sx/title/fluorescence width/quench width/agitation?/bar fraction/intensity/reading
\foreach \sx/\ttl/\fw/\qw/\ag/\bw/\inten/\read in {
   0/{calibration: water at $T$}/2.8pt/0.6pt/0/1.0/{$I=I_0$}/{reads $T$},
   6.2/{\small{respiring mitochondrion, bath at $T$}}/0.6pt/2.8pt/1/0.76/{$I\simeq0.76\,I_0$}/{reads $T+10$\,K}}{
\begin{scope}[shift={(\sx,0)}]
  \node[font=\small\bfseries,figNavy] at (2.0,3.35) {\ttl};
  % levels
  \draw[lvl] (0,0) -- (4,0) node[right,black,lbl] {$S_0$};
  \draw[lvl] (0,2.4) -- (4,2.4) node[right,black,lbl] {$S_1$};
  % absorption
  \draw[absorb] (0.45,0.05) -- (0.45,2.33);
  \node[lbl,figTeal!80!black,anchor=east,align=center] at (0.4,1.2) {light\\ $h\nu$};
  % fluorescence
  \draw[photon,line width=\fw] (1.35,2.35) -- (1.35,0.08);
  \node[lbl,figGold!60!black,anchor=west,align=left] at (1.5,1.8) {$k_r$\\ (emission)};
  % quenching over the barrier E_a
  \draw[quench,line width=\qw] (2.45,2.45) .. controls (2.7,3.05) and (3.05,3.05) .. (3.2,2.3) -- (3.2,0.08);
  \draw[densely dotted,gray] (2.3,2.85) -- (3.5,2.85);
  \node[lbl,gray!70!black,anchor=west] at (3.5,2.85) {$E_a$};
  \node[lbl,figCoral!85!black,anchor=west,align=left] at (3.3,1.55) {\ifnum\ag=1 $(1+\eta)k_{nr}$\else $k_{nr}$\fi\\ (quenching)};
  % heat released
  \draw[heat] (3.25,0.45) -- (3.9,0.75);
  \draw[heat] (3.25,0.25) -- (3.9,0.4);
  \node[lbl,figCoral!85!black,anchor=west] at (3.9,0.6) {heat};
  % agitation from the machines
  \ifnum\ag=1
    \draw[kick] (2.25,1.0) -- (2.95,1.3);
    \draw[kick] (2.25,0.65) -- (2.95,0.95);
    \node[lbl,figCoral!85!black,anchor=north] at (2.35,0.6) {agitation};
  \fi
  % intensity bar and reading
  \fill[figGold!25] (0,-0.75) rectangle (3.2,-0.45);
  \fill[figGold] (0,-0.75) rectangle ({3.2*\bw},-0.45);
  \draw[figNavy,line width=0.4pt] (0,-0.75) rectangle (3.2,-0.45);
  \node[lbl,anchor=west] at (3.3,-0.6) {\inten};
  \node[lbl,figNavy] at (1.6,-1.1) {\small{calibration curve $\Rightarrow$} \read};
\end{scope}}
\end{tikzpicture}
\caption{\small{The MTY thermometer. The excited state $S_1$ of the dye is left either by fluorescence (rate $k_r$) or by quenching over a barrier $E_a$ (rate $k_{nr}=a\,e^{-E_a/k_BT}$), which turns the excitation into heat\new{ (optical heat, from the excitation light)}; the intensity $I\propto k_r/(k_r+k_{nr})$ is read through the calibration curve. Left: calibration in water at $T$. Right: in a respiring mitochondrion the bath is still at $T$ and the barrier is unchanged, but agitation raises the activity of the quenching channel, $k_{nr}\to(1+\eta)k_{nr}$ with $\eta\simeq0.3$; the dye is dimmer by a factor $0.76$ and reads $T+10$\,K.}}
\label{fig:mty}
\end{figure}
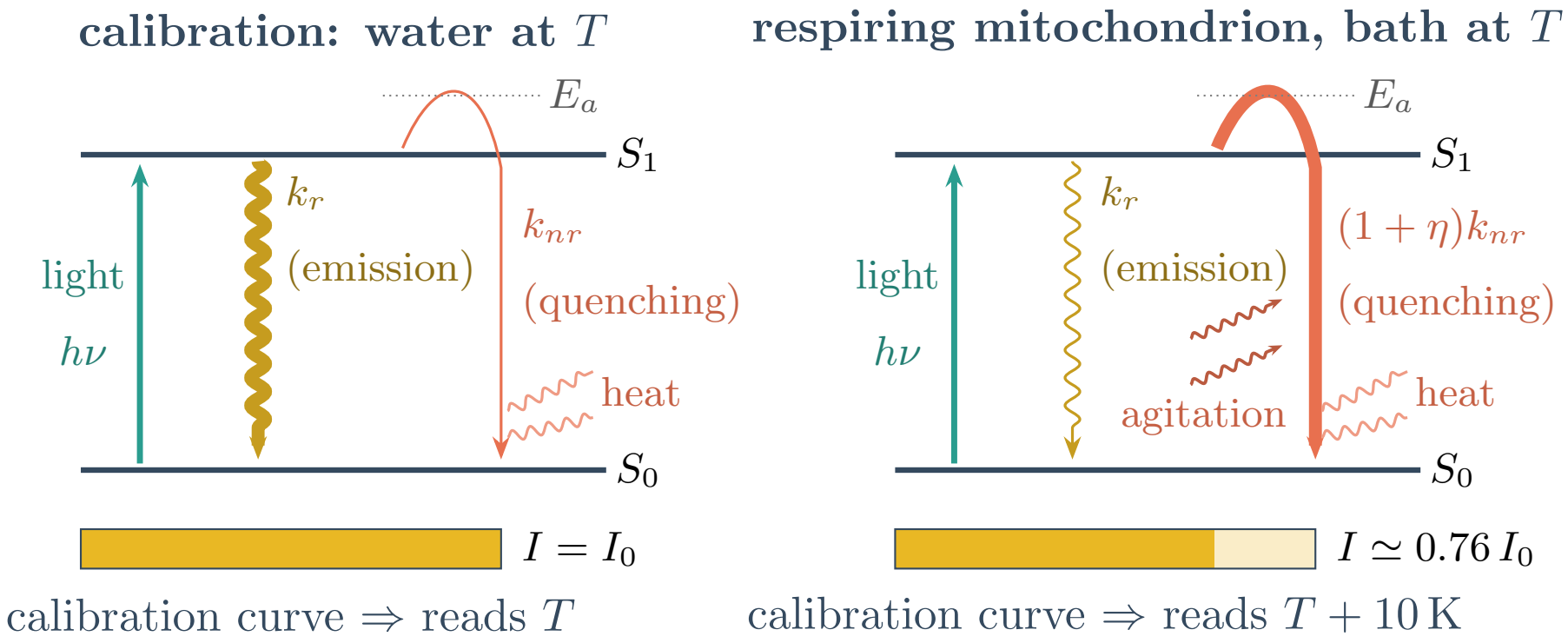

The essence is this: MTY reads 10\,K hot if its quenching channel is about 30\% faster inside respiring mitochondria than in the calibration solution. That is a statement about the activity of a channel on the nanosecond scale of the dye, with no \new{metabolic} heat flow behind it. MTY fluorescence is indeed known to depend on environment and viscosity~\cite{lane,arai}, as is typical for dyes whose non-radiative decay runs through an intramolecular coordinate~\cite{haidekker,kuimova}; how respiration could modify the quenching, and how to test it, is sketched in Section~\ref{sec:drive}.

\new{Two points need to be explicit. First, the time scales. The excited state of MTY lives nanoseconds, while the agitation of Section~\ref{sec:drive} reaches a given probe as discrete events at a rate of order seconds$^{-1}$. For MTY, $\eta$ is therefore not the effect of individual kicks, as it is for the three-state probe in Section~\ref{sec:3state}. It is the effect of the respiring environment as a whole (fluctuating fields from proton translocation, stresses in the crowded matrix) on the activity of the quenching coordinate, averaged over the moments when the dye is excited. Second, at a single bath temperature, a purely frenetic agitation and a static change of the prefactor $a$ (viscosity, binding, pH) give the same reading. They differ in how the reading responds to switching respiration off and to warming the bath (Sections~\ref{sec:drive} and~\ref{sec:warming}).} \note{A referee will ask how this differs from the ``calibration'' explanation quoted in Section~\ref{sec:paradox}. The answer proposed here: the dye reads its quenching rate correctly, but out of equilibrium that rate is no longer a function of the bath temperature alone; the tests separate the two.}

\subsection{Escape rates in the three-state probe}\label{sec:3state}

The same logic applies to the \del{toy probe}\new{three-state probe} of Fig.~\ref{fig:model}, where it can be compared with the population readings. The escape rate from state 1, $2\nu e^{-\beta(B-E_1)}$, does not involve $\varepsilon$: a thermometer built on the dwell time in state 1 reads exactly $T$, even while the population pair $(0,1)$ reads hot or inverted. The escape rate from state 0 is $2/\tau_p+\varepsilon=(2/\tau_p)(1+\lambda/2)$, so that in \eqref{arrh} we have $\eta=\lambda/2$ and $E_a=B$:
\begin{equation}\label{lifetime}
\beta^*=\beta-\frac{\log(1+\lambda/2)}{B},
\end{equation}
again a reading set by the barrier $B$, not by level spacings. For $\varepsilon=2$\,s$^{-1}$ one has $\lambda=0.15$, so $\eta=\lambda/2=0.075$ and $s=k_BT\log(1.075)/B=0.0065$, hence $\Delta T^*=Ts/(1-s)=2.0$\,K; for the population pair $(0,1)$, $u=0.050$ and $s=k_BT\log(1+u)/E_1=0.026$ give $\Delta T_1=8.2$\,K. The dwell time in state 0 reads only 2.0\,K hot, and $\Delta T_2=6.7$\,K from Eq.~\eqref{exact}: the same agitation is weighed by $1/E_1$ in the populations and by $1/B$ in the rates, with $E_1=0.05$\,eV and $B=0.3$\,eV. Populations and escape rates give different, computable answers, and neither is the temperature of the bath.

\section{The Clausius side}\label{clas}

The Clausius side concerns the heat that actually reaches the water. Two heat outputs must be kept apart. The first is the ordinary metabolic heat\new{, type (a)}. Mitochondria are the principal intracellular heat sources, but in the sense of a source term in the heat equation: they drive an outward heat flux and do not by themselves fix a local temperature. For a sphere of radius $R$ releasing a power $P$ into water of conductivity $\kappa$, the steady excess is $P/(4\pi\kappa R)$, \del{far below a millikelvin for any realistic metabolic power.}\new{about $3\times10^{-8}$\,K for the metabolic power $P\simeq0.1$\,pW of a mitochondrion~\cite{bionumbers,macherel}.} The second is the \new{agitation} heat $\bar\Pc$\new{, type (b),} carried by the very channel that makes a thermometer read hot: the agitation of the probe, or of the structure that the probe senses. \del{Only this second output bears on the paradox.}\new{This second output is what a hot reading actually costs, and it is the one that decides the paradox. (The optical heat of a dye, Section~\ref{sec:mty}, is a third output, present in calibration as well.)} Below we show that it saturates (Section~\ref{sec:saturating}) and that it can be choked off at the mechanical contact between the machines and the medium (Section~\ref{decoupling}). In both cases a large Boltzmann temperature coexists with a negligible heat current.

\subsection{Saturating heat}\label{sec:saturating}

Back to the three-state \del{system in}\new{probe of} Fig.~\ref{fig:model}\del{ representing a dye molecule, called probe}\new{, the slow molecular thermometer of Section~\ref{sec:drive}}. At stationarity, the agitation pumps the power $\bar\Pc=\varepsilon\,E_2\,[\rho(0)-\rho(2)]$ into the probe, all of which leaves as heat into the surrounding \del{fluid}\new{water through the thermal jumps}. Exactly,
\begin{equation}\label{power}
\bar\Pc=\frac{E_2}{\tau_p}\,\frac{3\lambda\,(y-1)\,x_1}{\lambda\,(4x_1+y+1)+3\,(x_1y+x_1+y)},\qquad x_1=e^{\beta E_1}.
\end{equation}
For weak agitation, ${\bar\Pc}\simeq(3/Z)\,[E_1E_2/(k_BT)^2]\,k_B\Delta T_1/\tau_p$, with $Z=1+e^{-\beta E_1}+e^{-\beta E_2}$ the equilibrium partition function. The factor multiplying $k_B\Delta T_1$ is $(3/Z)E_1E_2/(k_BT)^2\simeq22$ for the parameters of Fig.~\ref{fig:decoupling}: the heat released per relaxation time of the probe is some twenty times $k_B\Delta T_1$, about $0.6\,k_BT$ per $\tau_p=75$\,ms. This is an estimate of the same type as in~\cite{LeightonMachta2026}, but there the active noise must be slow; here the agitation is memoryless\del{ and the reading is cheap because the thermometer is slow}\new{, and a kelvin of excess reading costs little heat because the probe itself is slow (large $\tau_p$)}. In the opposite limit $\lambda\to\infty$, $\Teff(2)\to\infty$ while
\begin{equation}\label{pinf}
\bar\Pc\ \to\ \bar\Pc_\infty=\frac{3E_2}{\tau_p}\,\frac{(y-1)\,x_1}{4x_1+y+1}
\end{equation}
stays finite; see Fig.~\ref{fig:decoupling}(b). In this model, the heat output is capped by the rates at which the probe exchanges energy with the \del{fluid}\new{water}, not by the agitation. The more the probe is agitated, the more its populations are set by the agitation and the less by the bath: the thermal channel becomes the bottleneck, and the Boltzmann temperature grows without bound while the Clausius heat does not.

For the parameters of Fig.~\ref{fig:decoupling}, $\varepsilon=2$\,s$^{-1}$, \del{\eqref{lifetime}}\new{Eq.~\eqref{exact}} gives $\Delta T_1=8.2$\,K, $\Delta T_2=6.7$\,K and ${\bar\Pc}\simeq3\times10^{-8}$\,pW per probe, while the saturated output is only $\bar\Pc_\infty\simeq4\times10^{-6}$\,pW. With, e.g., $10^5$ probe molecules in one mitochondrion, the total is $\sim3\times10^{-3}$\,pW at $\varepsilon=2$\,s$^{-1}$, some $10^{10}$ times less than the $4\pi\kappa R\times10\,{\rm K}\simeq4\times10^{7}$\,pW needed to heat the matrix by 10\,K. \new{It is a few percent of the metabolic power of the mitochondrion, $\simeq0.1$\,pW, from which it must be drawn. At saturation, $10^5$ probes would take $0.4$\,pW, more than that budget, so strongly agitated probes must be fewer; even then the heat they deliver would warm the matrix by only $\sim10^{-7}$\,K.}
The water is not measurably heated; only the few agitated degrees of freedom of the probe are hot. That is the hot spot of~\cite{sun}: \del{the thermometer equilibrates with the agitation, not with the solvent}\new{the populations of the probe are set by the agitation as much as by the water}.

\subsection{Decoupling from the bath}\label{decoupling}

\del{A second mechanism acts one step earlier, between the machines and the medium the probe senses:}\new{Section~\ref{sec:saturating} took the agitation of the probe as given. We now ask what it costs the machines to produce it. Their kicks reach a probe through deformations of the membrane--protein scaffold in which they sit, and that scaffold is in contact with the water. A second mechanism acts at this contact:} persistent agitation can block the transmission of energy \del{at the contact between machine and medium}\new{from the machines to the water}. The simplest realistic contact is one coordinate $q$ of the interface (Fig.~\ref{fig:contact}(b)), with mass $m$ and a pinning stiffness $K$, pushed by the machines and rubbed by the medium:
\begin{equation}\label{gle}
m\ddot q=-Kq-\int_{-\infty}^{t}\gamma(t-s)\,\dot q(s)\,\mathrm{d}s+\xi(t)+f_{\rm ag}(t).
\end{equation}
Here $\gamma$ is the memory kernel of the medium (Ohmic for water, \new{$\gamma(t)=2\gamma\,\delta(t)$,} with Maxwell-type memory for a crowded viscoelastic network~\cite{mizuno}), $\xi$ is the thermal noise, with $\langle\xi(t)\xi(0)\rangle=k_BT\gamma(\new{|t|})$~\cite{zwanzig1973,caldeira1983}, and $f_{\rm ag}$ is the non-thermal force of the machines, with spectrum $S_{\rm ag}(\omega)=\int_{-\infty}^\infty \mathrm{d}t\,e^{i\omega t}\langle f_{\rm ag}(t)f_{\rm ag}(0)\rangle$. The dynamics is linear, so that the thermal and the agitation parts add, and the thermal part carries no net heat. The mean \new{agitation} heat delivered to the medium \new{per unit time, now per contact coordinate rather than per probe,} is
\begin{equation}\label{pheat}
\bar\Pc=\langle f_{\rm ag}\dot q\rangle=\int_{-\infty}^{\infty}\frac{\mathrm{d}\omega}{2\pi}\,\omega\,{\rm Im}\,\chi(\omega)\,S_{\rm ag}(\omega),\qquad
\chi(\omega)=\frac{1}{K-m\omega^2-i\omega\tilde\gamma(\omega)},
\end{equation}
with $\tilde\gamma(\omega)=\int_0^\infty dt\,e^{i\omega t}\gamma(t)$. It is the overlap of the agitation spectrum with the dissipative response of the contact: what counts is the agitation at the frequencies where the contact can dissipate, not its overall strength.

For exponentially correlated agitation, $\langle f_{\rm ag}(t)f_{\rm ag}(0)\rangle=f_0^2e^{-|t|/\tau}$ (a persistent random force~\cite{fodor}, or run-and-tumble~\cite{tailleur2008} with the same correlation), and an Ohmic medium, \eqref{pheat} gives exactly
\begin{equation}\label{pexact}
\bar\Pc=\frac{f_0^2\,\tau}{m+\gamma\tau+K\tau^2}.
\end{equation}
It is maximal at $\tau=\sqrt{m/K}$, with $\bar\Pc=f_0^2/(2\sqrt{mK}+\gamma)$, and falls as $f_0^2/K\tau$ for $\omega_0\tau\gg1$, $\omega_0=\sqrt{K/m}$. A slow persistent force moves a stiff contact quasi-statically and does little work on it. The remaining tail $f_0^2/K\tau$ comes from the cusp of the exponential correlation at $t=0$, i.e.\ from abrupt changes of the force. For run-and-tumble forcing it has a simple reading: each tumble flips $f_{\rm ag}$ from $\pm f_0$ to $\mp f_0$, the spring then relaxes from $\pm f_0/K$ to $\mp f_0/K$ and releases $2f_0^2/K$ into the medium, and tumbles occur at rate $1/2\tau$. For a force that varies smoothly, the contact simply follows, $q\simeq f_{\rm ag}/K$, and the heat drops further to $\gamma\langle\dot f_{\rm ag}^2\rangle/K^2\sim\gamma f_0^2/(K\tau)^2$. This suppression is a power law, not an exponential: an Ohmic medium dissipates at all frequencies.

A probe whose reading depends on the configuration of the contact (for instance a dye bound to the membrane next to a machine\new{; the third probe of Section~\ref{sec:paradox}}) behaves quite differently. Define its excess reading by $k_B\Delta T_{\rm conf}=K\langle q^2\rangle-k_BT$. In the overdamped case ($m=0$),
\begin{equation}\label{tconf}
k_B\Delta T_{\rm conf}=\frac{f_0^2}{K}\,\frac{K\tau}{K\tau+\gamma},\qquad
\bar\Pc=\frac{f_0^2}{K\tau+\gamma}=\frac{k_B\Delta T_{\rm conf}}{\tau}.
\end{equation}
Slowing the forcing at fixed $f_0$ therefore drives the reading up to its largest value, $T_{\rm conf}\to T+f_0^2/(Kk_B)$, while the heat falls as $1/\tau$. The heat is the excess configurational energy, delivered once per correlation time. A hot reading with a long correlation time carries little heat, just as for the three-state probe, where $\bar\Pc\simeq22\,k_B\Delta T_1/\tau_p$.

Figure~\ref{fig:contact} gives the picture behind~\eqref{gle} \cite{davies}. The machines sit in the inner membrane, which is folded into cristae. Their shape is held by rows of ATP-synthase dimers along the ridges and by protein complexes at the narrow cristae junctions, and the matrix they face is a crowded, viscoelastic gel~\cite{mizuno}. The coordinate $q$ is a local deformation of this membrane--protein scaffold next to a machine. The scaffold provides the pinning $K$, of order $1$\,pN/nm for a nanometre-sized patch, and water and lipids provide the friction $\gamma\sim10^{-11}$--$10^{-9}$\,kg\,s$^{-1}$, so that the contact relaxes in $\gamma/K\sim10$\,ns--$1\,\mu$s. \note{Give a source or a one-line estimate for $K\sim1$\,pN/nm (e.g.\ membrane bending rigidity over a nanometre patch).} The machines, however, push for $\tau\sim1$--$100$\,ms, set by their turnover rates of $10$--$10^3$\,s$^{-1}$ (Section~\ref{sec:drive}). In the overdamped form of~\eqref{pexact}, $\bar\Pc=f_0^2/(\gamma+K\tau)$, the heat is then smaller by a factor $\gamma/K\tau\sim10^{-7}$--$10^{-3}$ than the $f_0^2/\gamma$ an unpinned contact ($K=0$) would absorb, while the configurational excess $k_B\Delta T_{\rm conf}$ is at its maximum $f_0^2/K$, by~\eqref{tconf}. That is the sense in which the cristae architecture blocks the mechanical heat channel: it is a stiff contact, loaded and unloaded quasi-statically, so that the work the machines do on it while loading is returned while unloading. The estimate is the conservative one. It counts every abrupt change of $f_{\rm ag}$ as dissipative, and machine forces that change over times longer than $\gamma/K$ give even less. The free energy of the chemical cycle itself is not affected by this argument; it is dissipated in the chemistry and is part of the ordinary metabolic heat\new{, type (a)}.

The blocking, if any, happens at the contact and not in the water. Beyond the contact, the water does not localize energy. A temperature oscillation of frequency $f$ penetrates a distance $\delta=\sqrt{D_T/\pi f}$ ($D_T=1.43\times10^{-7}$\,m$^2$s$^{-1}$), that is, $70$ to $7\,\mu$m for $f=10$--$10^3$\,Hz, or about 13 to 130 mitochondrial radii; $\delta<R$ only above $2\times10^{5}$\,Hz. Whatever heat crosses the contact simply spreads over the cell and joins the metabolic heat flux.

\subsection{Summary}

A thermometer reads populations\new{, escape rates} or a configuration \new{of its probe}; the heat it implies is a different quantity. Both models of this section give the \new{agitation} heat as the excess reading times a rate: $\bar\Pc\simeq22\,k_B\Delta T_1/\tau_p$ for the three-state probe, and $\bar\Pc=k_B\Delta T_{\rm conf}/\tau$ for the contact. A hot reading therefore carries little heat whenever that rate is small. For the probe, the thermal channel saturates: the Boltzmann temperature grows without bound while $\bar\Pc$ stays below $\bar\Pc_\infty$. For the contact, the machines load the stiff cristae scaffold over $\tau\sim1$--$100$\,ms, much slower than its relaxation time $\gamma/K\sim10$\,ns--$1\,\mu$s, so that most of the work is returned on unloading while the configurational reading is at its largest. \new{For MTY, the hot reading only requires a faster quenching channel; the extra heat that this releases is optical, drawn from the excitation light.} With the numbers above, the heat that goes with a reading several kelvin above ambient is some $10^{10}$ times smaller than what a 10\,K rise of the matrix would require, and the water cannot hold such a rise anyway at micrometre scales. Mitochondria remain heat sources through their ordinary metabolism. What they do not do is heat their matrix by the amount the dye reports: the Boltzmann temperature of the probe and the Clausius temperature of the water separate.

\definecolor{figNavy}{HTML}{34495E}
\definecolor{figCoral}{HTML}{E8704F}
\definecolor{figTeal}{HTML}{2A9D8F}
\begin{figure}[t]
\centering
\begin{tikzpicture}[font=\small,
  machine/.style={circle,fill=figCoral,inner sep=0pt,minimum size=4pt},
  probe/.style={star,star points=5,star point ratio=2.3,fill=yellow!80!orange,draw=orange!70!black,line width=0.3pt,inner sep=0pt,minimum size=6.5pt},
  lbl/.style={font=\footnotesize,inner sep=1.5pt},
  lead/.style={gray!60!black,line width=0.4pt},
  kick/.style={figCoral,line width=0.7pt,-{Stealth[length=3pt]},decorate,decoration={snake,amplitude=0.9pt,segment length=3.5pt,post length=3pt}}]

% ================= (a) mitochondrion =================
\node[font=\normalsize] at (-3.7,2.25) {(a)};
% outer membrane / intermembrane space
\filldraw[fill=gray!15,draw=figNavy,line width=1pt] (0,0) ellipse (3.0cm and 1.55cm);
% inner membrane / matrix
\filldraw[fill=figCoral!10,draw=figNavy,line width=1pt] (0,0) ellipse (2.72cm and 1.28cm);
% cristae: fingers from the inner membrane into the matrix (x, sign: 1 = from top, -1 = from bottom)
\foreach \x/\s in {-1.65/1,-0.55/-1,0.55/1,1.65/-1}{
  \pgfmathsetmacro{\ym}{1.28*sqrt(1-(\x/2.72)^2)}
  \pgfmathsetmacro{\yt}{\s*(\ym+0.06)}
  \pgfmathsetmacro{\yb}{\s*(\ym-1.55)}
  \fill[gray!15,rounded corners=3pt] (\x-0.15,\yt) -- (\x-0.15,\yb) -- (\x+0.15,\yb) -- (\x+0.15,\yt) -- cycle;
  \draw[figNavy,line width=0.8pt,rounded corners=3pt] (\x-0.15,\s*\ym+\s*0.02) -- (\x-0.15,\yb) -- (\x+0.15,\yb) -- (\x+0.15,\s*\ym+\s*0.02);
  \foreach \t in {0.35,0.75}{
    \node[machine] at (\x-0.15,{\s*\ym+\t*(\yb-\s*\ym)}) {};
    \node[machine] at (\x+0.15,{\s*\ym+\t*(\yb-\s*\ym)}) {};}
}
% probes in the matrix
\foreach \p in {(-2.2,-0.15),(-1.1,0.55),(-1.05,-0.6),(0.0,0.35),(0.05,-0.75),(1.1,0.6),(1.1,-0.35),(2.2,0.2)}{\node[probe] at \p {};}
% agitation kicks from machines towards probes
\draw[kick] (-0.43,-0.25) -- (-0.08,0.22);
\draw[kick] (0.70,0.30) -- (1.0,0.52);
\draw[kick] (-1.5,0.1) -- (-1.15,0.45);
% heat leaving freely
\draw[figTeal,line width=0.9pt,-{Stealth[length=4pt]},decorate,decoration={snake,amplitude=1.4pt,segment length=6pt,post length=4pt}] (2.55,1.0) -- (3.1,1.55);
\node[lbl,figTeal!80!black,align=center,anchor=south] at (3.3,1.6) {heat leaves freely\\$\delta\simeq7$--$70\,\mu$m$\,\gg R$};
% labels
\draw[lead] (-2.55,0.9) -- (-3.05,1.6) node[lbl,anchor=south] {outer membrane};
\draw[lead] (-1.65,-1.25) -- (-2.6,-1.85) node[lbl,anchor=north] {crista (inner membrane)};
\draw[lead] (0.6,-0.9) -- (0.9,-1.85) node[lbl,anchor=north] {matrix};
% zoom marker
\draw[densely dashed,figNavy] (1.8,0.05) circle (0.32);
\node[lbl,figNavy] at (2.25,-0.35) {b};
% legend
\begin{scope}[shift={(-3.3,-2.6)}]
  \node[machine] at (0,0) {}; \node[lbl,anchor=west] at (0.1,0) {respiratory complex};
  \node[probe] at (3.35,0) {}; \node[lbl,anchor=west] at (3.5,0) {probe (dye)};
  \draw[kick] (5.3,-0.08) -- (5.75,0.08); \node[lbl,anchor=west] at (5.8,0) {agitation};
\end{scope}

% ================= (b) the contact =================
\begin{scope}[shift={(5.3,0)}]
\node[font=\normalsize] at (-0.1,2.15) {(b)};
\draw[densely dashed,figNavy,rounded corners=4pt] (0,-2.95) rectangle (5.6,1.95);
% scaffold wall
\fill[pattern=north east lines,pattern color=gray] (0.35,-0.75) rectangle (0.6,0.75);
\draw[line width=1pt,figNavy] (0.6,-0.75) -- (0.6,0.75);
\node[lbl,anchor=north west] at (0.2,-0.8) {scaffold};
% spring K
\draw[line width=0.8pt,figNavy,decorate,decoration={coil,aspect=0.45,segment length=4pt,amplitude=5pt,pre length=3pt,post length=3pt}] (0.6,0) -- (1.8,0);
\node[lbl] at (1.2,0.4) {$K$};
% block q
\filldraw[fill=figCoral!15,draw=figNavy,line width=0.8pt] (1.8,-0.35) rectangle (2.55,0.35);
\node at (2.175,0) {$q$};
% dashpot gamma
\draw[line width=0.8pt,figNavy] (2.55,0) -- (3.2,0) (3.2,-0.16) -- (3.2,0.16)
  (3.05,-0.24) -- (3.65,-0.24) -- (3.65,0.24) -- (3.05,0.24) (3.65,0) -- (4.0,0);
\node[lbl] at (3.35,0.45) {$\gamma$};
% water
\fill[figTeal!12] (4.0,-0.75) rectangle (4.95,0.75);
\draw[line width=1pt,figNavy] (4.0,-0.75) -- (4.0,0.75);
\node[lbl,align=center,figTeal!80!black] at (4.48,0) {water\\at $T$};
% persistent machine force
\draw[figCoral,line width=1.1pt,-{Stealth}] (2.175,1.15) -- (2.175,0.4);
\node[lbl,figCoral!85!black,anchor=west] at (2.25,0.85) {$f_{\rm ag}(t)$};
\draw[figCoral,line width=0.7pt] (0.4,0.95) -- (0.75,0.95) -- (0.75,1.2) -- (1.45,1.2) -- (1.45,0.95) -- (1.8,0.95);
\draw[{Stealth[length=2.5pt]}-{Stealth[length=2.5pt]},line width=0.4pt] (0.75,1.3) -- (1.45,1.3); \node[lbl,anchor=south] at (1.1,1.38) {$\tau\sim1$--$100$\,ms};
% message
\node[lbl,align=left,anchor=north west] at (0.2,-1.3) {$\gamma/K\sim$\,ns--$\mu$s$\;\ll\;\tau$: slow loading\\[1pt] configuration hot,\\[1pt] heat $\bar\Pc\simeq f_0^2/K\tau$ small};
\end{scope}
\end{tikzpicture}
\caption{\small{The contact. (a) Cartoon of a mitochondrion ($R\simeq0.5\,\mu$m): respiratory complexes sit on the cristae of the inner membrane, next to the probe molecules, and agitate them. \new{The heat that leaves is the metabolic heat plus the small agitation heat.} (b) The contact of Eq.~\eqref{gle}: a scaffold coordinate $q$, pinned with stiffness $K$, rubbed by the water \new{and lipids} with friction $\gamma$, and pushed by the persistent machine force $f_{\rm ag}$.}}
\label{fig:contact}
\end{figure}
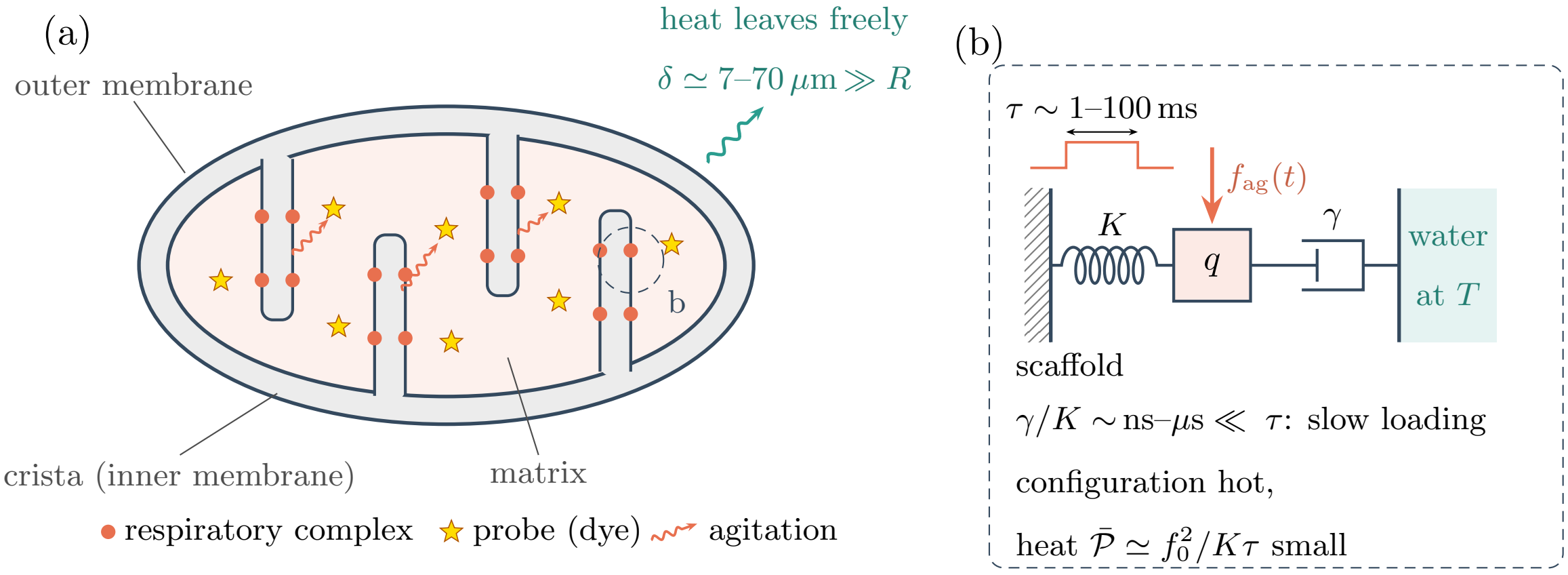

\section{Warming the bath: hot matrix or hot probe?}\label{sec:warming}

\begin{figure}[t]
\centering
\includegraphics[width=\linewidth]{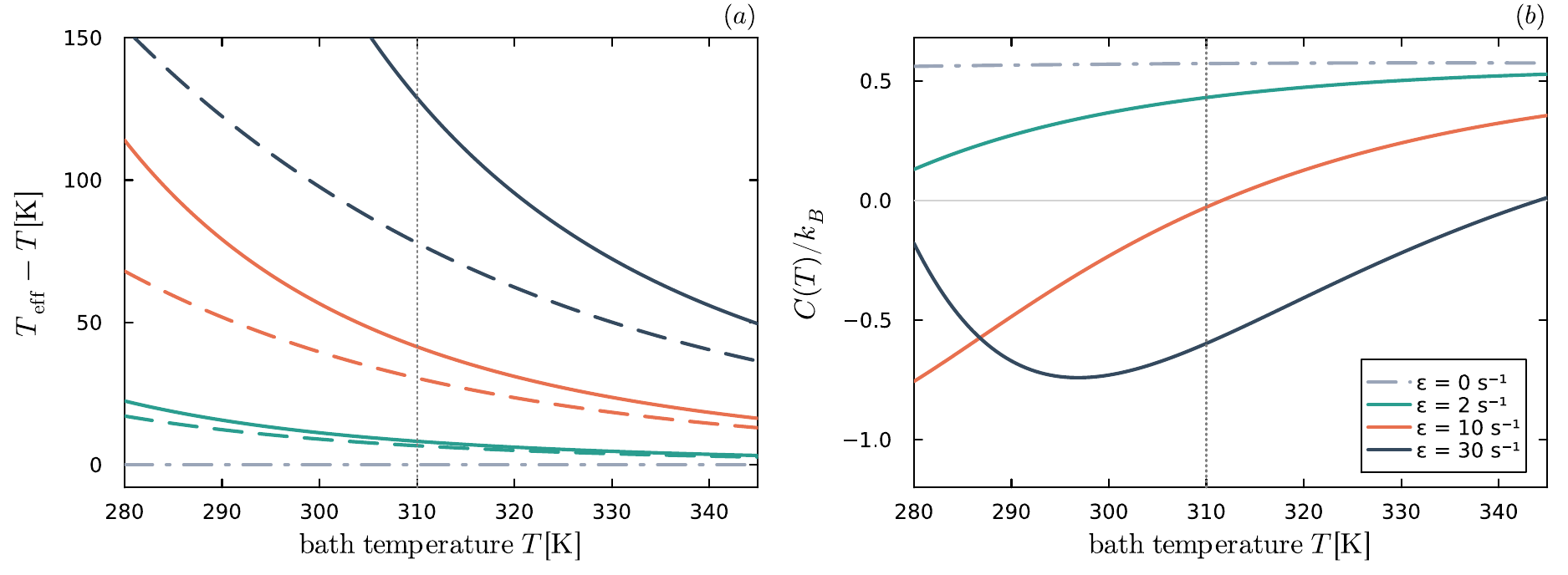}
\caption{\small{Warming the bath. (a) Excess temperature read from the pairs $(0,1)$ (solid) and $(0,2)$ (dashed) {\it versus} bath temperature, for several agitation rates $\varepsilon$. (b) Nonequilibrium heat capacity \eqref{heatcap} of the \new{three-state} probe, negative for the larger agitation rates. Parameters as in Fig.~\ref{fig:decoupling}, with $B_a=0$; dotted line at 310\,K.}}
\label{fig:warming}
\end{figure}

Changing the bath temperature gives a test that separates a hot matrix from a hot probe. If the matrix were really at $T+\Delta T$, with $\Delta T$ set by a heat source, every thermometer calibrated in equilibrium would follow the bath with slope $\mathrm{d}T^*/\mathrm{d}T=1$, or with a larger slope if the heat source itself speeds up with temperature. Under agitation the slope \new{of the three-state probe} is smaller than one, and it differs from one reading to another. The excess reading decreases with $T$ because the thermal transitions of the probe speed up while the agitation does not; see Fig.~\ref{fig:warming}(a). For $\varepsilon=2$\,s$^{-1}$ at 310\,K, the population reading $T+\Delta T_1$ rises by only $0.75$\,K per kelvin of the bath, \new{the reading $T+\Delta T_2$ by $0.81$\,K,} and the escape-rate reading~\eqref{lifetime} \new{(not shown in Fig.~\ref{fig:warming})} by $0.94$\,K.

Metabolism, and with it the agitation, also speeds up with temperature. If $\varepsilon\propto e^{-\beta B_a}$, the excess still decreases for weak agitation as long as $B>B_a+2k_BT$, with $B$ the barrier of the thermal transitions. At stronger agitation the reading can even go the wrong way: for $\varepsilon=10$\,s$^{-1}$ and $B_a=0$, the reading $T+\Delta T_1$ decreases with $T$ below 316\,K. Warming the bath then makes the populations less uniform over the energy levels, and the \del{dye}\new{probe} reports cooling while the sample is being warmed. A matrix heated by a source that does not slow down with temperature cannot show that.

\new{For MTY the outcome depends on how the agitation enters the quenching channel. If it adds a quenching rate that does not depend on temperature, as $\varepsilon$ adds to the escape rate of the three-state probe, then $\eta$ falls as $e^{-\beta E_a}$ when the bath is warmed, and Eq.~\eqref{arrh} gives a slope of about $0.82$ for a reading 10\,K above a bath at 38\,$^\circ$C. If instead it multiplies the activity by a fixed factor $1+\eta$, as a static change of the prefactor $a$ would, the slope is $(T^*/T)^2\simeq1.07$, close to that of real heating. A slope clearly below one would therefore point to agitation; a slope at or above one would not rule it out.} \note{This qualification is needed: with the multiplicative form of Section~\ref{sec:classB} as it stands, the warming test does not separate agitation from heating for MTY.}

The Clausius side shows the same anomaly, as a nonequilibrium heat capacity that can become negative~\cite{boksenbojm,negative}. \new{The heat here is the excess heat, type (d): the heat exchanged with the water while the probe adjusts to a new bath temperature, on top of the steady agitation heat.} It is built on the excess heat of steady-state thermodynamics~\cite{oono,hatanosasa,komatsu}:
\begin{equation}\label{heatcap}
C(T)=-\sum_x V_T(x)\,\frac{\mathrm{d}\rho_T(x)}{\mathrm{d}T},\qquad L V_T=q-\langle q\rangle_T,
\end{equation}
where $\rho_T$ is the stationary distribution of the probe at bath temperature $T$, $q$ is the heat flux from the probe into the water, and $L$ is the backward generator. $C(T)\,\mathrm{d}T$ is the heat the probe absorbs from the water, on top of the steady dissipation, while it relaxes to the stationary state at $T+\mathrm{d}T$. Without agitation it is the equilibrium (Schottky) heat capacity, $0.57\,k_B$ at 310\,K. Agitation lowers it ($0.43\,k_B$ at $\varepsilon=2$\,s$^{-1}$), and it becomes negative from \del{$\varepsilon\simeq9$\,s$^{-1}$}\new{$\varepsilon\simeq9.5$\,s$^{-1}$} on; see Fig.~\ref{fig:warming}(b). A negative $C$ means that the probe gives heat back to the water while the bath is being warmed. This sets in close to where the population reading starts to fall with $T$ ($\varepsilon\simeq8$\,s$^{-1}$ at 310\,K). The two thresholds need not coincide, since $C$ weighs all levels through $V_T$, while $\Delta T_1$ involves only the pair $(0,1)$. Both sides tell the same story: as the bath temperature goes up, the Boltzmann temperature of the probe goes down and the probe releases heat~\cite{negative}.

\section{Conclusion}\label{sec:concl}
\del{The mitochondria paradox disappears once thermometers are read for what they measure. Population thermometers report the quasipotential of the probe and escape-rate thermometers its dynamical activity. Both carry time-symmetric kinetic information, and in an agitated system both read hot, with different excesses (here $8$ and $2$\,K for the same agitation), neither being the temperature of the bath. The heat delivered to the surroundings is a separate quantity. It saturates under strong agitation, as in the three-state probe, and is attenuated at the machine-bath interface, the scaffolded cristae membrane, for slow, persistent forcing, although thermal waves in water reach far beyond a mitochondrion. The metabolic heat itself, about $0.1$\,pW, still leaves the mitochondrion and warms it by only $\sim10^{-8}$\,K; what the contact limits is the extra heat that the hot readings would seem to require. That extra heat is tiny: about $3\times10^{-8}$\,pW per probe in the three-state model, and about $3\times10^{-3}$\,pW for $10^5$ such probes in a mitochondrion, a warming of about $10^{-9}$\,K.}
\note{The deleted last lines said that the contact limits ``the extra heat that the hot readings would seem to require''. That heat ($4\times10^7$\,pW) is never produced; what the contact limits is the agitation heat. The rewrite below states the resolution in three steps.}

\new{The mitochondria paradox arises from reading a molecular thermometer as the temperature of the water around it. Once the thermometer is read for what it measures, the paradox disappears, in three steps.}

\new{\emph{What the readings are.} A population thermometer reports the quasipotential of its probe molecule, and an escape-rate thermometer, such as MTY, the dynamical activity of one of its channels. Both carry time-symmetric kinetic information. In an agitated probe both read hot, with different excesses ($8.2$ and $2.0$\,K for the same agitation of the three-state probe), and neither is the temperature of the water. For MTY, a quenching channel 30\% faster than in calibration is enough to read 10\,K hot.}

\new{\emph{What the readings cost.} The heat that the agitation delivers through the probe to the water is a separate quantity. In the three-state probe it is $3\times10^{-8}$\,pW per probe at an 8\,K reading, about $3\times10^{-3}$\,pW for $10^5$ probes in a mitochondrion, and it saturates under strong agitation. At the contact between the machines and the water it is suppressed further, by a factor $\gamma/K\tau\sim10^{-7}$--$10^{-3}$, because the machines load the stiff cristae scaffold slowly. This heat warms the matrix by about $10^{-9}$\,K.}

\new{\emph{What is not affected.} The metabolic heat of the mitochondrion, about $0.1$\,pW, still leaves through the water, as it must, and warms the matrix by about $3\times10^{-8}$\,K. Water conducts it away over many mitochondrial radii.}

\new{A 10\,K reading and a nanokelvin warming of the water are therefore compatible. They are different temperatures: the Boltzmann (or kinetic) temperature of the probe, set by the agitation, and the Clausius temperature of the water, set by heat exchange and equal to that of the cell. The two can be told apart experimentally by comparing thermometers of different class or activation energy, by switching respiration off, and by warming the bath, which an agitated probe follows with a slope below one and may even report as cooling.}

Mitochondria may well \new{read} hot, but in the sense of population statistics and activity \new{of their thermometers}, not in the sense of heat.

\begin{acknowledgments}
FK is supported by the Research Foundation--Flanders (FWO) through postdoctoral fellowship 1232926N.
\end{acknowledgments}

\bibliography{hotv2}

@article{chretien,
  author  = {Chr{\'e}tien, Dominique and B{\'e}nit, Paule and Ha, Hyung-Ho and Keipert, Susanne and El-Khoury, Riyad and Chang, Young-Tae and Jastroch, Martin and Jacobs, Howard T. and Rustin, Pierre and Rak, Malgorzata},
  title   = {Mitochondria are physiologically maintained at close to 50\,$^\circ${C}},
  journal = {PLoS Biol.},
  volume  = {16},
  pages   = {e2003992},
  year    = {2018}
}

@article{okabe,
  author  = {Okabe, Kohki and Inada, Noriko and Gota, Chie and Harada, Yoshie and Funatsu, Takashi and Uchiyama, Seiichi},
  title   = {Intracellular temperature mapping with a fluorescent polymeric thermometer and fluorescence lifetime imaging microscopy},
  journal = {Nat. Commun.},
  volume  = {3},
  pages   = {705},
  year    = {2012}
}

@article{kucsko,
  author  = {Kucsko, G. and Maurer, P. C. and Yao, N. Y. and Kubo, M. and Noh, H. J. and Lo, P. K. and Park, H. and Lukin, M. D.},
  title   = {Nanometre-scale thermometry in a living cell},
  journal = {Nature},
  volume  = {500},
  pages   = {54},
  year    = {2013}
}

@article{baffou,
  author  = {Baffou, Guillaume and Rigneault, Herv{\'e} and Marguet, Didier and Jullien, Ludovic},
  title   = {A critique of methods for temperature imaging in single cells},
  journal = {Nat. Methods},
  volume  = {11},
  pages   = {899},
  year    = {2014}
}

@article{suzuki2015,
  author  = {Suzuki, Madoka and Zeeb, Vadim and Arai, Satoshi and Oyama, Kotaro and Ishiwata, Shin'ichi},
  title   = {The $10^5$ gap issue between calculation and measurement in single-cell thermometry},
  journal = {Nat. Methods},
  volume  = {12},
  pages   = {802},
  year    = {2015}
}

@book{bionumbers,
  author    = {Milo, Ron and Phillips, Rob},
  title     = {Cell Biology by the Numbers},
  publisher = {Garland Science},
  address   = {New York},
  year      = {2015}
}

@article{macherel,
  author  = {Macherel, David and Haraux, Francis and Guillou, Herv{\'e} and Bourgeois, Olivier},
  title   = {The conundrum of hot mitochondria},
  journal = {Biochim. Biophys. Acta Bioenerg.},
  volume  = {1862},
  pages   = {148348},
  year    = {2021}
}

@article{lane,
  author  = {Lane, Nick},
  title   = {Hot mitochondria?},
  journal = {PLoS Biol.},
  volume  = {16},
  pages   = {e2005113},
  year    = {2018}
}

@article{fahimi,
  author  = {Fahimi, Parham and Matta, Ch{\'e}rif F.},
  title   = {The hot mitochondrion paradox: reconciling theory and experiment},
  journal = {Trends Chem.},
  volume  = {4},
  pages   = {96},
  year    = {2022}
}

@article{casasjou,
  author  = {Casas-V{\'a}zquez, J. and Jou, D.},
  title   = {Temperature in non-equilibrium states: a review of open problems and current proposals},
  journal = {Rep. Prog. Phys.},
  volume  = {66},
  pages   = {1937},
  year    = {2003}
}

@article{puglisi,
  author  = {Puglisi, A. and Sarracino, A. and Vulpiani, A.},
  title   = {Temperature in and out of equilibrium: A review of concepts, tools and attempts},
  journal = {Phys. Rep.},
  volume  = {709--710},
  pages   = {1--60},
  year    = {2017}
}

@article{negative,
  author  = {Bogers, Lander and Khodabandehlou, Faezeh and Maes, Christian},
  title   = {Negative specific heats: where {C}lausius and {B}oltzmann entropies separate},
  journal = {Phys. Chem. Chem. Phys.},
  volume  = {27},
  pages   = {15009--15023},
  year    = {2025}
}

@article{frenesy,
  author  = {Maes, Christian},
  title   = {Frenesy: time-symmetric dynamical activity in nonequilibria},
  journal = {Phys. Rep.},
  volume  = {850},
  pages   = {1--33},
  year    = {2020}
}

@article{cugliandolo2011,
  author  = {Cugliandolo, Leticia F.},
  title   = {The effective temperature},
  journal = {J. Phys. A: Math. Theor.},
  volume  = {44},
  pages   = {483001},
  year    = {2011}
}

@article{wulibchaber,
  author  = {Wu, Xiao-Lun and Libchaber, Albert},
  title   = {Particle diffusion in a quasi-two-dimensional bacterial bath},
  journal = {Phys. Rev. Lett.},
  volume  = {84},
  pages   = {3017},
  year    = {2000}
}

@article{maggi,
  author  = {Maggi, Claudio and Paoluzzi, Matteo and Pellicciotta, Nicola and Lepore, Alessia and Angelani, Luca and Di Leonardo, Roberto},
  title   = {Generalized energy equipartition in harmonic oscillators driven by active baths},
  journal = {Phys. Rev. Lett.},
  volume  = {113},
  pages   = {238303},
  year    = {2014}
}

@article{fodor,
  author  = {Fodor, {\'E}tienne and Nardini, Cesare and Cates, Michael E. and Tailleur, Julien and Visco, Paolo and van Wijland, Fr{\'e}d{\'e}ric},
  title   = {How far from equilibrium is active matter?},
  journal = {Phys. Rev. Lett.},
  volume  = {117},
  pages   = {038103},
  year    = {2016}
}

@misc{sun,
  title={The Sun within: active processes from two-temperature models},
  author={Khodabandehlou, Faezeh and Maes, Christian},
  year={2024},
  eprint={2310.14059},
  archivePrefix={arXiv},
  primaryClass={cond-mat.stat-mech},
  url={https://arxiv.org/abs/2310.14059}
}

@article{ckp,
  author  = {Cugliandolo, Leticia F. and Kurchan, Jorge and Peliti, Luca},
  title   = {Energy flow, partial equilibration, and effective temperatures in systems with slow dynamics},
  journal = {Phys. Rev. E},
  volume  = {55},
  pages   = {3898},
  year    = {1997}
}

@misc{LeightonMachta2026,
  author = {Leighton, Matthew P. and Machta, Benjamin B.},
  title = {Nonequilibrium fluctuations could explain the hot mitochondria paradox},
  year = {2026},
  eprint = {arXiv:2611.28225v1 [cond-mat.stat-mech]},
  archivePrefix = {arXiv},
  primaryClass = {cond-mat.stat-mech}
}

@article{seifert,
  author  = {Seifert, Udo},
  title   = {Stochastic thermodynamics, fluctuation theorems and molecular machines},
  journal = {Rep. Prog. Phys.},
  volume  = {75},
  pages   = {126001},
  year    = {2012}
}

@book{peliti,
  author    = {Peliti, Luca and Pigolotti, Simone},
  title     = {Stochastic Thermodynamics: An Introduction},
  publisher = {Princeton University Press},
  address   = {Princeton},
  year      = {2021}
}

@article{arai,
  author  = {Arai, Satoshi and Suzuki, Madoka and Park, Sung-Jin and Yoo, Jung Sun and Wang, Lu and Kang, Nam-Young and Ha, Hyung-Ho and Chang, Young-Tae},
  title   = {Mitochondria-targeted fluorescent thermometer monitors intracellular temperature gradient},
  journal = {Chem. Commun.},
  volume  = {51},
  pages   = {8044--8047},
  year    = {2015}
}

@article{haidekker,
  author  = {Haidekker, Mark A. and Theodorakis, Emmanuel A.},
  title   = {Molecular rotors---fluorescent biosensors for viscosity and flow},
  journal = {Org. Biomol. Chem.},
  volume  = {5},
  pages   = {1669},
  year    = {2007}
}

@article{kuimova,
  author  = {Kuimova, Marina K. and Botchway, Stanley W. and Parker, Anthony W. and Balaz, Milan and Collins, Hazel A. and Anderson, Harry L. and Suhling, Klaus and Ogilby, Peter R.},
  title   = {Imaging intracellular viscosity of a single cell during photoinduced cell death},
  journal = {Nat. Chem.},
  volume  = {1},
  pages   = {69},
  year    = {2009}
}

@article{mizuno,
  author  = {Mizuno, Daisuke and Tardin, Catherine and Schmidt, C. F. and MacKintosh, F. C.},
  title   = {Nonequilibrium mechanics of active cytoskeletal networks},
  journal = {Science},
  volume  = {315},
  pages   = {370},
  year    = {2007}
}

@article{guo,
  author  = {Guo, Ming and Ehrlicher, Allen J. and Jensen, Mikkel H. and Renz, Malte and Moore, Jeffrey R. and Goldman, Robert D. and Lippincott-Schwartz, Jennifer and Mackintosh, Frederick C. and Weitz, David A.},
  title   = {Probing the stochastic, motor-driven properties of the cytoplasm using force spectrum microscopy},
  journal = {Cell},
  volume  = {158},
  pages   = {822},
  year    = {2014}
}

@article{turlier,
  author  = {Turlier, H. and Fedosov, D. A. and Audoly, B. and Auth, T. and Gov, N. S. and Sykes, C. and Joanny, J.-F. and Gompper, G. and Betz, T.},
  title   = {Equilibrium physics breakdown reveals the active nature of red blood cell flickering},
  journal = {Nat. Phys.},
  volume  = {12},
  pages   = {513},
  year    = {2016}
}

@article{battle,
  author  = {Battle, Christopher and Broedersz, Chase P. and Fakhri, Nikta and Geyer, Veikko F. and Howard, Jonathon and Schmidt, Christoph F. and MacKintosh, Fred C.},
  title   = {Broken detailed balance at mesoscopic scales in active biological systems},
  journal = {Science},
  volume  = {352},
  pages   = {604},
  year    = {2016}
}

@article{yasuda,
  author  = {Yasuda, Ryohei and Noji, Hiroyuki and Yoshida, Masasuke and Kinosita, Kazuhiko and Itoh, Hiroyasu},
  title   = {Resolution of distinct rotational substeps by submillisecond kinetic analysis of {F$_1$}-{ATP}ase},
  journal = {Nature},
  volume  = {410},
  pages   = {898},
  year    = {2001}
}

@article{boksenbojm,
  author  = {Boksenbojm, Eliran and Maes, Christian and Neto{\v c}n{\'y}, Karel and Pe{\v s}ek, Ji{\v r}{\'\i}},
  title   = {Heat capacity in nonequilibrium steady states},
  journal = {EPL},
  volume  = {96},
  pages   = {40001},
  year    = {2011}
}

@article{oono,
  author  = {Oono, Yoshitsugu and Paniconi, Marco},
  title   = {Steady state thermodynamics},
  journal = {Prog. Theor. Phys. Suppl.},
  volume  = {130},
  pages   = {29},
  year    = {1998}
}

@article{hatanosasa,
  author  = {Hatano, Takahiro and Sasa, Shin-ichi},
  title   = {Steady-state thermodynamics of {L}angevin systems},
  journal = {Phys. Rev. Lett.},
  volume  = {86},
  pages   = {3463},
  year    = {2001}
}

@article{komatsu,
  author  = {Komatsu, Teruhisa S. and Nakagawa, Naoko and Sasa, Shin-ichi and Tasaki, Hal},
  title   = {Steady-state thermodynamics for heat conduction: microscopic derivation},
  journal = {Phys. Rev. Lett.},
  volume  = {100},
  pages   = {230602},
  year    = {2008}
}

@article{homma,
  author  = {Homma, Mitsumasa and Takei, Yoshiaki and Murata, Atsushi and Inoue, Takashi and Takeoka, Shinji},
  title   = {A ratiometric fluorescent molecular probe for visualization of mitochondrial temperature in living cells},
  journal = {Chem. Commun.},
  volume  = {51},
  pages   = {6194--6197},
  year    = {2015}
}

@article{davies,
author = {Karen M. Davies  and Mike Strauss  and Bertram Daum  and Jan H. Kief  and Heinz D. Osiewacz  and Adriana Rycovska  and Volker Zickermann  and Werner Kühlbrandt },
title = {Macromolecular organization of ATP synthase and complex I in whole mitochondria},
journal = {Proceedings of the National Academy of Sciences},
volume = {108},
number = {34},
pages = {14121-14126},
year = {2011},
doi = {10.1073/pnas.1103621108},
URL = {https://www.pnas.org/doi/abs/10.1073/pnas.1103621108}}

@article{caldeira1983,
  author  = {Caldeira, A. O. and Leggett, A. J.},
  title   = {Quantum tunnelling in a dissipative system},
  journal = {Ann. Phys. (N.Y.)},
  volume  = {149},
  pages   = {374},
  year    = {1983}
}

@article{zwanzig1973,
  author  = {Zwanzig, Robert},
  title   = {Nonlinear generalized {L}angevin equations},
  journal = {J. Stat. Phys.},
  volume  = {9},
  pages   = {215},
  year    = {1973}
}

@article{tailleur2008,
  author  = {Tailleur, J. and Cates, M. E.},
  title   = {Statistical mechanics of interacting run-and-tumble bacteria},
  journal = {Phys. Rev. Lett.},
  volume  = {100},
  pages   = {218103},
  year    = {2008}
}

\end{document}